\PassOptionsToPackage{table}{xcolor}
\documentclass[sigconf,nonacm]{acmart}

\usepackage{adjustbox}
\usepackage{enumitem}
\graphicspath{{figures/}}
\newcommand{\tm}{\ensuremath{\times}}
\newcommand{\ndcg}{nDCG@10}

\setlist[itemize]{leftmargin=*,topsep=2pt,itemsep=1pt,parsep=0pt}

\begin{document}

\title[Quantize, Repair, Check]{Quantize, Repair, Check:\\How Far LLM Embedders and Rerankers Can Go Below 16 Bits}

\titlenote{Author's version, licensed under CC BY 4.0. Accepted as a short paper at the Twentieth ACM International Conference on Web Search and Data Mining (WSDM '27), February 15--19, 2027, Hong Kong, China. The Version of Record will be available at \url{https://doi.org/10.1145/3862322.3877509}.}
\author{Lorenz Wendlinger}
\orcid{0000-0001-9459-6244}
\authornote{Corresponding author: lorenz.wendlinger@th-deg.de}
\affiliation{\institution{TH Deggendorf}\city{Deggendorf}\country{Germany}}
\author{Wissal Messikh}
\orcid{0009-0007-6454-1534}
\affiliation{\institution{TH Deggendorf}\city{Deggendorf}\country{Germany}}
\author{Michael Dinzinger}
\orcid{0009-0003-1747-5643}
\affiliation{\institution{Universität Passau}\city{Passau}\country{Germany}}
\author{Florian Wahl}
\orcid{0000-0002-1163-1399}
\affiliation{\institution{TH Deggendorf}\city{Deggendorf}\country{Germany}}
\renewcommand{\shortauthors}{Wendlinger et al.}

\begin{abstract}
Quantizing a generative language model's weights to 4 bits reduces memory to a third at little cost in accuracy.
Retrieval pipelines now run LLM rerankers and embedders alongside the generator and may quantize them the same way.
For sixteen such models, we ask how far they can be quantized while staying within $\pm$0.01 \ndcg{} of 16 bits, what repairs the loss beyond that point, and whether it can be predicted without relevance judgments.
On deeply judged TREC DL pools, how far differs by model: from Q8\_0 to Q3\_K\_M, for a median file 61\% smaller.
The common Q4\_K\_M already costs both Qwen3 rerankers 0.013, which shallow benchmarks miss. llama.cpp's importance matrix (imatrix), computed from MS MARCO text, is a free repair that removes up to nine tenths of the Q3\_K\_M loss; with a small low-rank adapter where needed, twelve models hold at Q3\_K\_M (median saving over all sixteen: 66\%).
Without judgments, the overlap of a quantized model's top 10 with its own 16-bit run predicts whether a level fails (AUC 0.93), also for unseen models, formats, engines and repairs (AUC 0.96, 89\% right); on a new collection, its threshold must match the number of judged queries and the list depth.
\end{abstract}



\maketitle

\section{Introduction}

Small open retrieval models such as Qwen3-Embedding and Qwen3-Reranker~\cite{zhang2025qwen3emb} fit on one consumer GPU next to a generator, and engines quantize them with a single flag.
Saved memory can go to a larger ranker or to the generator, whose answers improve with its precision~\cite{mekala2025quantlong} and, within limits, with more retrieved context~\cite{yue2025inference,jin2025longrag}.
Whether this is safe is not known.
The evidence comes from text generation, where 4-bit weights cost little  accuracy~\cite{kurtic2025bf16,kurt2026whichquant}, and from retrieval benchmarks with few relevance judgments per query.

Neither fits rankers: a ranking depends on small score differences between candidates, which generation metrics such as perplexity average away and sparse judgments may not register.
Nor is it clear what to do when a level loses quality, or how to notice the loss without deep judgments, which few deployers have for their data.
We therefore ask how far LLM rerankers and embedders can be quantized while staying within $\pm$0.01 \ndcg{} of 16 bits (RQ1), what repairs the loss below it, at what cost (RQ2), and whether the loss can be predicted without relevance judgments (RQ3).

\paragraph{Contributions.}
No study tests the GGUF levels of rankers for equivalence on deeply judged lists, compares repairs for a level that fails, or validates a judgment-free check against equivalence verdicts.
We contribute:
\begin{itemize}
\item \textbf{How far, and how to test it.}
Sixteen rerankers and embedders from Q8\_0 to Q2\_K, tested for equivalence on deeply judged lists, with full-corpus and out-of-domain checks: the safe level ranges from Q8\_0 to Q3\_K\_M, no model property we checked predicts it, and the shallowly judged benchmarks used so far miss the 4-bit reranker losses.
\item \textbf{The first comparison of repairs for rankers}, at equal size: llama.cpp's free importance matrix (imatrix)~\cite{llamacpp4861} helps most models that lose, a closed-form low-rank adapter~\cite{zhang2024lqer,liu2024eora} beats it on about half of them but rarely per byte, and neither targets the ranking itself.
\item \textbf{A check without judgments}: the top-10 overlap with a 16-bit run predicts the verdict and carries over to unseen models, formats and engines, and, with its threshold matched to the number of judged queries, to TREC-COVID.

\end{itemize}

\begin{figure*}[t]
\centering
\includegraphics[width=\textwidth, trim=7 7 9 7, clip]{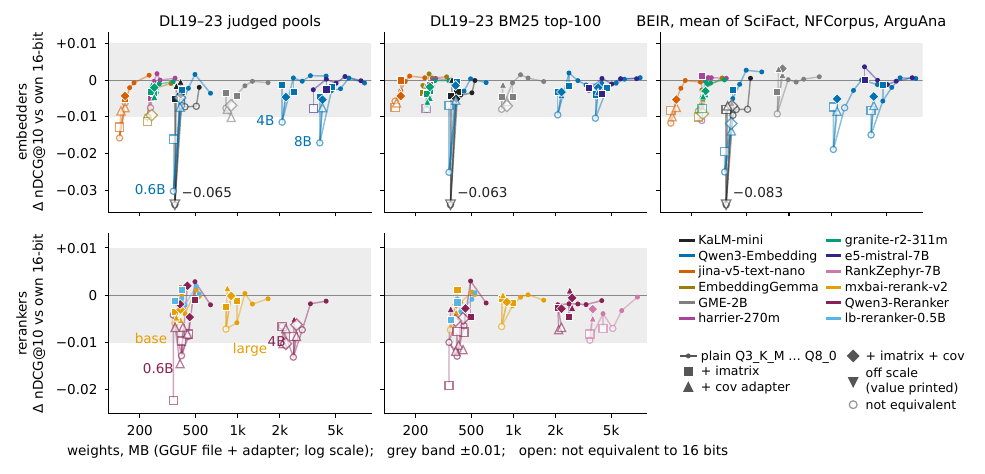}
\caption{Repairs against memory: change in \ndcg{} vs.\ the model's own 16-bit weights (losses beyond 0.034 cut off) over GGUF file plus adapter size (log scale).
Lines and dots: plain levels Q3\_K\_M to Q8\_0; thin lines link each to its repairs (larger markers); open: not equivalent on that benchmark.
A repair pays off above the plain line. Grey: $\pm$0.01; BEIR: embedders only.}
\Description{Five panels and a legend, embedders and rerankers by DL judged pools, DL BM25 lists and BEIR.
Plain level curves drop steeply at Q3\_K\_M for KaLM-mini and Qwen3-Embedding-0.6B; imatrix links go straight up, adapter links up and slightly right.}
\label{fig:fixes}
\end{figure*}

\section{Related work}

\paragraph{Quantized retrieval models.}
Weight quantization of retrieval models has so far been measured on sparsely judged benchmarks.
Zhou et al.~\cite{zhou2026undetected} report that 4-bit retrievers lose quality on BEIR~\cite{thakur2021beir} and often change the top document, especially when the top two scores are close; Han~\cite{han2026where} maps how post-training quantization affects embedders; Yang et al.~\cite{yang2026lowprecision} show that low precision creates score ties whose resolution can change evaluation results.
Rank1~\cite{weller2025rank1} reports 4-bit (AWQ) LLM rerankers on small benchmarks; only EmbeddingGemma~\cite{vera2025embeddinggemma} ships quantization-aware-trained versions.
The proposed fixes allocate precision by the score gap~\cite{zhou2026undetected} or by how far each module moves the embeddings~\cite{han2026drift}.
Judgment depth matters: quantization moves \ndcg{} by about 0.01, and incomplete judgments lower scores and destabilize system rankings~\cite{buckley2004incomplete}. Except on TREC-COVID, our BEIR subsets judge 9--31\% of a top 10.
\paragraph{Repairs from text generation.} llama.cpp's \textit{imatrix} weights each weight's rounding error by its input's activations on calibration text~\cite{llamacpp4861}.
LQER and EoRA~\cite{zhang2024lqer,liu2024eora} add a low-rank, activation-weighted approximation of the quantization error.
None of these has been tested as a repair for retrievers.

\paragraph{Fidelity instead of judgments.}
Agreement with the original model is a known proxy for quality: for generators, answer flips and KL divergence~\cite{dutta2024accuracy} follow task scores, except close to the original~\cite{nikolic2026displacement}; for retrieval, the top-two score gap predicts top-1 changes~\cite{zhou2026undetected}.
None is validated against a labeled equivalence verdict.

\section{Setup}

\paragraph{Models.}
Five pointwise rerankers (Qwen3-Reranker-0.6B and 4B, mxbai-rerank-base-v2 and large-v2~\cite{lee2025mxbaiv2}, lb-reranker-0.5B~\cite{lightblue2025lbreranker}), the listwise RankZephyr-7B~\cite{pradeep2023rankzephyr}, seven causal embedders (Qwen3-Embedding-0.6B, 4B and 8B, e5-mistral-7b-instruct~\cite{wang2024e5mistral}, GME-Qwen2-VL-2B~\cite{zhang2025gme}, KaLM-mini~\cite{hu2025kalm}, harrier-270m~\cite{microsoft2026harrier}) and three bidirectional ones (Embedding\-Gemma-300m~\cite{vera2025embeddinggemma}, jina-embeddings-v5-text-nano~\cite{akram2026jinav5}, granite-embedding-311m-multilingual-r2~\cite{awasthy2026granitemlr2}).
All GGUF results use llama.cpp~\cite{ggml2023llamacpp} (b9246), at levels Q8\_0 to Q2\_K and at 16 bits; vLLM runs are marked as such.
Q8\_0 stores about 8.5 bits per weight, Q4\_K\_M and Q3\_K\_M 4.8--6.4 and 3.9--6.0.

\paragraph{Repairs.}
(1)~\emph{imatrix}: llama.cpp's importance matrix from 361 chunks of 512 tokens of MS MARCO~\cite{bajaj2016msmarco} passages and queries in each model's prompt format.
Alternatives use the target corpora, WikiText, passages or queries only, or 16 chunks.
(2)~\emph{Low-rank adapter} (``cov''): for every linear layer, the rank-$r$ SVD of $EM$, where $E$ is the quantization error and $MM^\top$ the covariance of the layer's inputs on 1,000 MS MARCO training queries with passages, regularized by $0.01\,\overline{\mathrm{diag}}$; it corrects the error where the activations are, in the spirit of EoRA~\cite{liu2024eora}, and is served as a LoRA with \texttt{--lora} ($r$ = 8 or 32).
(3)~Both: an imatrix base with an adapter fitted to its own error.
Their one-off cost differs widely by model and level: the imatrix adds no bytes and takes 1--140 minutes, the adapter adds 9--175\,MB and 1--32 GPU minutes; a level up adds 4--30\% to the file.

\paragraph{Data and protocol.}
We rerank, or rank by cosine similarity, two kinds of candidate lists for the TREC DL 2019--2023 passage queries~\cite{craswell2020dl19,craswell2021dl20,craswell2025dl21,craswell2025dl22,craswell2025dl23}: the \emph{judged pools}, every passage assessed for a query (DL22 subsampled by grade to at most 200 passages per query, DL22/23 reduced to near-duplicate representatives; 277 human queries), and the \emph{BM25 top-100 lists} (94--100\% of their top 10 judged; 273 queries).
As an out-of-domain check, we use the judged pools and BM25 lists of TREC-COVID~\cite{voorhees2020treccovid} (50 queries) and the full corpora of BEIR SciFact, NFCorpus and ArguAna~\cite{thakur2021beir} (2,029 queries) for the embedders.
Rerankers get only shallowly judged BEIR top-30 pools.
Every comparison is paired (one setting changed), with 16-bit reruns as a noise check.
A configuration is \emph{equivalent} to 16 bits if the 90\% paired-bootstrap interval of its \ndcg{} difference lies within $\pm$0.01 (TOST~\cite{schuirmann1987comparison}); otherwise it counts as a loss, even if its estimate is under 0.01. Brackets give 95\% intervals.
The recovered share of a repair is $1-\Delta_\mathrm{repair}/\Delta_\mathrm{plain}$.

\paragraph{Why deep judgments.}
The verdict depends on how deeply a collection is judged.
On these BEIR reranking pools (six sets), Q4\_K\_M is equivalent to 16 bits for both Qwen3 rerankers; on the DL judged pools it loses 0.0128 [0.0039, 0.0216] (0.6B) and 0.0131 [0.0066, 0.0196] (4B), and the 0.6B model's loss recurs on the judged pools of TREC-COVID and NeuCLIR~\cite{lawrie2023neuclir22,lawrie2024neuclir23,lawrie2025neuclir24} (the 4B's on neither) and on German MIRACL-de~\cite{zhang2023miracl} (0.016--0.020).
Thinning the DL judgments like shallow benchmarks shrinks differences 1.4--5.4\tm{}, so that one thinned benchmark detects the 4-bit reranker loss in at most 22\% of draws, as known for incomplete judgments~\cite{buckley2004incomplete}.

\paragraph{Statistics.}
We test equivalence: a significance test passes any level on a benchmark too small or shallow to show its loss; the margin, fixed in advance, is about 1.5\% of the 16-bit \ndcg{}.
A model's safe level is its smallest level that, like every larger level, is equivalent on both lists (RankZephyr: BM25 lists only); this rule needs no correction for testing several levels.
With 277 queries, a configuration passes only if its estimate is within about $\pm$0.006.
Generative AI tools assisted with writing code and running experiments; we reviewed the code and verified all results.

\begin{table*}[t]
\centering\small\setlength{\tabcolsep}{4pt}
\caption{How far each model quantizes, and what the fixes add: nDCG@10 and its difference $\Delta$ to the model's own 16-bit weights, both $\times$100, on the DL19--23 judged pools (n = 277; RankZephyr: BM25 lists, n = 273). Underlined: the smallest plain level equivalent on both DL lists, with every larger level; boxed: the smallest equivalent configuration with fixes. Right: file-size savings against F16 (median 61\% plain, 66\% with fixes).}
\label{tab:s_fixes}
\begin{adjustbox}{max width=\textwidth}
\begin{tabular}{lrr@{\hspace{\dimexpr2\tabcolsep+6pt}}r@{\hspace{\dimexpr2\tabcolsep+6pt}}r@{\hspace{\dimexpr2\tabcolsep+6pt}}rr@{\hspace{\dimexpr2\tabcolsep+6pt}}rrrr@{\hspace{\dimexpr2\tabcolsep+6pt}}r@{\hspace{\dimexpr2\tabcolsep+6pt}}rr}
\toprule
 &  & \multicolumn{1}{c}{Q8\_0} & \multicolumn{1}{c}{Q6\_K} & \multicolumn{1}{c}{Q5\_K\_M} & \multicolumn{2}{c}{Q4\_K\_M} & \multicolumn{4}{c}{Q3\_K\_M} & \multicolumn{1}{c}{Q2\_K} & \multicolumn{2}{c}{saving vs F16} \\
\cmidrule(lr){3-3}\cmidrule(lr){4-4}\cmidrule(lr){5-5}\cmidrule(lr){6-7}\cmidrule(lr){8-11}\cmidrule(lr){12-12}\cmidrule(lr){13-14}
model & \shortstack{16-bit\\nDCG@10} & plain & plain & plain & plain & + ims & plain & + ims & + cov & + ims + cov & plain & plain & fixes \\
\midrule
\multicolumn{14}{l}{\textit{pointwise rerankers}} \\
Qwen3-Reranker-0.6B & 64.9 & \cellcolor[HTML]{FAEFF0}$-$0.20 & \cellcolor[HTML]{ECF2F8}\underline{+0.29} & \cellcolor[HTML]{F2D7DA}\textbf{$-$0.87} & \cellcolor[HTML]{EDC9CD}\textbf{$-$1.28} & \cellcolor[HTML]{F1D4D7}\textbf{$-$0.97} & \cellcolor[HTML]{F7E7E9}\textbf{$-$0.42} & \cellcolor[HTML]{E2A8AF}\textbf{$-$2.23} & \cellcolor[HTML]{EBC3C8}\textbf{$-$1.45} & \cellcolor[HTML]{FAEFF0}$-$0.19$^{b}$ & \cellcolor[HTML]{C14655}\color{white}\textbf{$-$28.32} & \cellcolor[HTML]{C9E5CC}59\% & \cellcolor[HTML]{C2E1C5}62\%$^{1}$ \\
Qwen3-Reranker-4B & 71.7 & \cellcolor[HTML]{FAF1F2}$-$0.13 & \cellcolor[HTML]{FAEFF1}\underline{$-$0.18} & \cellcolor[HTML]{F3DCDF}\textbf{$-$0.73} & \cellcolor[HTML]{EDC8CC}\textbf{$-$1.31} & \cellcolor[HTML]{F2D7DB}\textbf{$-$0.87} & \cellcolor[HTML]{F4DFE1}\textbf{$-$0.65} & \cellcolor[HTML]{F4DFE1}\textbf{$-$0.66} & \cellcolor[HTML]{F4DDE0}\textbf{$-$0.71} & \cellcolor[HTML]{F0D2D5}\textbf{$-$1.03} & \cellcolor[HTML]{C14655}\color{white}\textbf{$-$8.28} & \cellcolor[HTML]{C9E4CB}59\% & \cellcolor[HTML]{B4DAB7}69\%$^{2}$ \\
lb-reranker-0.5B & 65.1 & \cellcolor[HTML]{F5F8FB}+0.03 & \cellcolor[HTML]{F0F5F9}+0.19 & \cellcolor[HTML]{F9EEF0}$-$0.21 & \cellcolor[HTML]{FBF3F4}$-$0.07 & \cellcolor[HTML]{F2F6FA}+0.11 & \cellcolor[HTML]{FBF2F3}{\setlength{\fboxsep}{1pt}\fbox{\underline{$-$0.12}}} & \cellcolor[HTML]{FAF1F3}$-$0.12 & -- & -- & \cellcolor[HTML]{E7B7BD}\textbf{$-$1.79} & \cellcolor[HTML]{BDDFC0}64\% & = \\
mxbai-rerank-base-v2 & 67.8 & \cellcolor[HTML]{FCF5F6}$-$0.02 & \cellcolor[HTML]{F2F6FA}+0.11 & \cellcolor[HTML]{F7E8EA}$-$0.39 & \cellcolor[HTML]{FCF5F6}\underline{$-$0.01} & \cellcolor[HTML]{F1F6FA}+0.14 & \cellcolor[HTML]{F5E1E4}\textbf{$-$0.59} & \cellcolor[HTML]{F8EAEB}{\setlength{\fboxsep}{1pt}\fbox{$-$0.34}} & \cellcolor[HTML]{F6E3E6}$-$0.52 & \cellcolor[HTML]{F8EBED}$-$0.30 & \cellcolor[HTML]{E8B9BF}\textbf{$-$1.73} & \cellcolor[HTML]{C6E3C9}60\% & \cellcolor[HTML]{BDDFC0}64\% \\
mxbai-rerank-large-v2 & 70.6 & \cellcolor[HTML]{FBF3F4}$-$0.08 & \cellcolor[HTML]{FAEFF0}$-$0.19 & \cellcolor[HTML]{F5F8FB}+0.04 & \cellcolor[HTML]{F5E1E4}\underline{$-$0.58} & \cellcolor[HTML]{FBF2F3}$-$0.12 & \cellcolor[HTML]{F4DDDF}\textbf{$-$0.72} & \cellcolor[HTML]{F9EDEF}{\setlength{\fboxsep}{1pt}\fbox{$-$0.24}} & \cellcolor[HTML]{FCF5F6}$-$0.01 & \cellcolor[HTML]{FCF5F6}$-$0.02 & \cellcolor[HTML]{C95E6B}\color{white}\textbf{$-$4.33} & \cellcolor[HTML]{B5DBB8}68\% & \cellcolor[HTML]{AAD5AE}73\% \\
\multicolumn{14}{l}{\textit{listwise reranker (BM25 top-100 lists)}} \\
RankZephyr-7B & 62.5 & \cellcolor[HTML]{FBF4F5}$-$0.04 & \cellcolor[HTML]{F8EAEC}\underline{$-$0.33} & \cellcolor[HTML]{F4DDE0}\textbf{$-$0.70} & \cellcolor[HTML]{F7E8EA}$-$0.39 & \cellcolor[HTML]{F4DDE0}\textbf{$-$0.71} & \cellcolor[HTML]{F1D4D8}\textbf{$-$0.95} & \cellcolor[HTML]{F2D9DC}\textbf{$-$0.82} & \cellcolor[HTML]{F6E5E7}{\setlength{\fboxsep}{1pt}\fbox{$-$0.49}} & \cellcolor[HTML]{F8EBED}$-$0.29 & \cellcolor[HTML]{D98C95}\textbf{$-$3.02} & \cellcolor[HTML]{C9E4CB}59\% & \cellcolor[HTML]{A8D4AB}75\% \\
\multicolumn{14}{l}{\textit{causal embedders}} \\
harrier-270m & 63.5 & \cellcolor[HTML]{F4F8FB}+0.05 & \cellcolor[HTML]{FCF6F6}0.00 & \cellcolor[HTML]{F0F5F9}+0.17 & \cellcolor[HTML]{FBF4F5}{\setlength{\fboxsep}{1pt}\fbox{\underline{$-$0.04}}} & \cellcolor[HTML]{F8EBEC}$-$0.32 & \cellcolor[HTML]{F3DBDE}\textbf{$-$0.76} & \cellcolor[HTML]{F6E5E7}$-$0.48$^{b}$ & -- & -- & \cellcolor[HTML]{C34A59}\color{white}\textbf{$-$4.89} & \cellcolor[HTML]{D2E9D4}54\% & = \\
Qwen3-Embedding-0.6B & 63.1 & \cellcolor[HTML]{F8E9EB}$-$0.36 & \cellcolor[HTML]{F1F5FA}+0.15 & \cellcolor[HTML]{F9EEEF}\underline{$-$0.22} & \cellcolor[HTML]{F4DDE0}\textbf{$-$0.69} & \cellcolor[HTML]{F9EDEE}{\setlength{\fboxsep}{1pt}\fbox{$-$0.26}} & \cellcolor[HTML]{D88B95}\textbf{$-$3.03} & \cellcolor[HTML]{E9BDC3}\textbf{$-$1.61} & \cellcolor[HTML]{F3DCDF}\textbf{$-$0.74} & \cellcolor[HTML]{F6E5E7}\textbf{$-$0.48} & \cellcolor[HTML]{C14655}\color{white}\textbf{$-$19.14} & \cellcolor[HTML]{C0E0C3}63\% & \cellcolor[HTML]{B8DCBB}67\% \\
Qwen3-Embedding-4B & 69.8 & \cellcolor[HTML]{F2F6FA}+0.11 & \cellcolor[HTML]{F2F6FA}+0.12 & \cellcolor[HTML]{FCF5F5}$-$0.03 & \cellcolor[HTML]{F4F8FB}\underline{+0.06} & \cellcolor[HTML]{F8EAEC}$-$0.32 & \cellcolor[HTML]{EECDD2}\textbf{$-$1.15} & \cellcolor[HTML]{FAF1F2}{\setlength{\fboxsep}{1pt}\fbox{$-$0.14}} & \cellcolor[HTML]{F7E8EA}$-$0.40 & \cellcolor[HTML]{F6E5E8}$-$0.47 & \cellcolor[HTML]{C14655}\color{white}\textbf{$-$7.92} & \cellcolor[HTML]{B3DAB7}69\% & \cellcolor[HTML]{A8D4AC}74\% \\
Qwen3-Embedding-8B & 70.3 & \cellcolor[HTML]{FBF3F4}$-$0.08 & \cellcolor[HTML]{F4F8FB}+0.05 & \cellcolor[HTML]{F9EDEF}$-$0.24 & \cellcolor[HTML]{F9ECED}\underline{$-$0.29} & \cellcolor[HTML]{FAF0F1}$-$0.17 & \cellcolor[HTML]{E8BABF}\textbf{$-$1.71} & \cellcolor[HTML]{F6E5E7}{\setlength{\fboxsep}{1pt}\fbox{$-$0.47}} & \cellcolor[HTML]{F3DBDE}\textbf{$-$0.75} & \cellcolor[HTML]{F6E3E5}$-$0.54 & \cellcolor[HTML]{C14655}\color{white}\textbf{$-$6.96} & \cellcolor[HTML]{B3DAB6}69\% & \cellcolor[HTML]{A8D4AB}75\% \\
e5-mistral-7b-instruct & 70.3 & \cellcolor[HTML]{FCF5F6}$-$0.02 & \cellcolor[HTML]{F3F7FA}+0.10 & \cellcolor[HTML]{FBF3F4}$-$0.09 & \cellcolor[HTML]{F5F8FB}+0.02 & \cellcolor[HTML]{F9EDEE}$-$0.25 & \cellcolor[HTML]{F9ECEE}{\setlength{\fboxsep}{1pt}\fbox{\underline{$-$0.26}}} & \cellcolor[HTML]{F3DADD}\textbf{$-$0.78} & -- & -- & \cellcolor[HTML]{DE9CA4}\textbf{$-$2.55} & \cellcolor[HTML]{A5D3A9}76\% & = \\
KaLM-mini & 61.2 & \cellcolor[HTML]{FAEFF0}\underline{$-$0.20} & \cellcolor[HTML]{F4DDDF}\textbf{$-$0.72} & \cellcolor[HTML]{F3DCDF}\textbf{$-$0.73} & \cellcolor[HTML]{F5E1E4}\textbf{$-$0.59} & \cellcolor[HTML]{F8EAEC}$-$0.32 & \cellcolor[HTML]{C14655}\color{white}\textbf{$-$6.48} & \cellcolor[HTML]{F6E4E6}{\setlength{\fboxsep}{1pt}\fbox{$-$0.50}} & \cellcolor[HTML]{FBF4F5}$-$0.04 & \cellcolor[HTML]{F7E8EA}$-$0.38 & \cellcolor[HTML]{C14655}\color{white}\textbf{$-$10.71} & \cellcolor[HTML]{E3F1E4}47\% & \cellcolor[HTML]{BDDFC0}64\% \\
GME-2B & 64.6 & \cellcolor[HTML]{FBF3F4}$-$0.07 & \cellcolor[HTML]{FCF5F5}$-$0.04 & \cellcolor[HTML]{FAF0F1}$-$0.16 & \cellcolor[HTML]{F7E8EA}\underline{$-$0.40} & \cellcolor[HTML]{F7E7E9}$-$0.43 & \cellcolor[HTML]{F3DBDE}\textbf{$-$0.77} & \cellcolor[HTML]{F8E9EB}{\setlength{\fboxsep}{1pt}\fbox{$-$0.35}} & \cellcolor[HTML]{F0D2D6}\textbf{$-$1.02} & \cellcolor[HTML]{F4DEE0}\textbf{$-$0.69} & \cellcolor[HTML]{C44D5C}\color{white}\textbf{$-$4.80} & \cellcolor[HTML]{B5DBB8}68\% & \cellcolor[HTML]{AAD5AE}73\% \\
\multicolumn{14}{l}{\textit{bidirectional embedders}} \\
EmbeddingGemma-300m & 68.0 & \cellcolor[HTML]{FBF2F3}$-$0.09 & \cellcolor[HTML]{F9EEF0}$-$0.21 & \cellcolor[HTML]{FAF1F2}$-$0.13 & \cellcolor[HTML]{F9ECEE}{\setlength{\fboxsep}{1pt}\fbox{\underline{$-$0.28}}} & -- & \cellcolor[HTML]{F0D2D6}\textbf{$-$1.00} & \cellcolor[HTML]{EFCED2}\textbf{$-$1.14} & \cellcolor[HTML]{F8E9EB}$-$0.35 & \cellcolor[HTML]{F1D4D8}\textbf{$-$0.96} & \cellcolor[HTML]{E0A2A9}\textbf{$-$2.40} & \cellcolor[HTML]{C3E2C6}62\% & = \\
granite-r2-311m & 57.8 & \cellcolor[HTML]{FBF4F5}$-$0.05 & \cellcolor[HTML]{FBF2F3}$-$0.11 & \cellcolor[HTML]{F8EAEB}$-$0.35 & \cellcolor[HTML]{F9ECED}\underline{$-$0.28} & \cellcolor[HTML]{F8E9EB}$-$0.36 & \cellcolor[HTML]{F7E6E8}$-$0.45$^{b}$ & \cellcolor[HTML]{F8EBEC}{\setlength{\fboxsep}{1pt}\fbox{$-$0.32}} & \cellcolor[HTML]{F7E6E8}$-$0.46 & \cellcolor[HTML]{FAEFF0}$-$0.21 & \cellcolor[HTML]{EECBD0}\textbf{$-$1.21} & \cellcolor[HTML]{C5E3C8}60\% & \cellcolor[HTML]{C1E1C4}62\% \\
jina-v5-text-nano & 67.3 & \cellcolor[HTML]{F2F6FA}+0.13 & \cellcolor[HTML]{FBF3F4}$-$0.08 & \cellcolor[HTML]{F9EEF0}\underline{$-$0.21} & \cellcolor[HTML]{F5E0E3}\textbf{$-$0.62} & \cellcolor[HTML]{F6E4E6}$-$0.51 & \cellcolor[HTML]{E9BEC4}\textbf{$-$1.58} & \cellcolor[HTML]{EDC9CD}\textbf{$-$1.28} & \cellcolor[HTML]{F3DBDE}\textbf{$-$0.76} & \cellcolor[HTML]{F7E7E9}{\setlength{\fboxsep}{1pt}\fbox{$-$0.43}} & \cellcolor[HTML]{C14655}\color{white}\textbf{$-$8.63} & \cellcolor[HTML]{C5E2C7}61\% & \cellcolor[HTML]{BFDFC1}64\% \\
\bottomrule
\end{tabular}
\end{adjustbox}
\par\smallskip\footnotesize\raggedright
Red: below 16 bits, blue: above, darker with size (saturated from $\pm$5). Green: file saving. Bold: not equivalent within $\pm$1 (TOST), i.e. a loss, on the judged pools; $^{b}$ equivalent on the judged pools but not on the BM25 lists. ims: importance matrix (MS MARCO text); cov: low-rank adapter (rank 32; cov8: rank 8). Savings: GGUF file plus adapter against F16; = the plain level is already the smallest. RankZephyr: BM25 lists. Q8\_0 size of e5-mistral-7b-instruct estimated from Qwen3-Embedding-0.6B ratios. $^{1}$ Q5\_K\_M+ims+cov8 (Qwen3-Reranker-0.6B) and $^{2}$ Q4\_K\_M+cov8 (Qwen3-Reranker-4B), not columns. harrier-270m is zero-padded to width 768 for the k-quant blocks (exact). --: not measured.
\end{table*}

\section{How far: plain quantization}
\label{sec:howfar}

\paragraph{The safe level differs by model.}
Plain GGUF weights stay within $\pm$0.01 of 16 bits on both DL candidate lists down to Q3\_K\_M for two models (lb-reranker, e5-mistral), Q4\_K\_M for eight, Q5\_K\_M for two, Q6\_K for the Qwen3 rerankers and RankZephyr, and only Q8\_0 for KaLM-mini (Table~\ref{tab:s_fixes}).
The median file is 61\% smaller than the 16-bit one, between 47\% and 76\%.
Neither size nor model type predicts the level (the two 7B models hold to Q6\_K and Q3\_K\_M), nor does the backbone: KaLM-mini and mxbai-rerank-base-v2 share one of the same shape, yet at Q3\_K\_M one loses 0.065, the other 0.006.
FP8 weights and activations in vLLM~\cite{kwon2023vllm} are equivalent for all 14 models tested and score 1.5--2.0\tm{} as fast at equal VRAM (four models timed); weight-only formats do not speed up llama.cpp (throughput +8\% to $-$16\%), as scoring is a compute-bound prefill.
At equal memory, it buys a larger model: against the smaller model of a family at 16 bits, the larger one at Q3\_K\_M needs 0.64--1.06\tm{} the weights and gains 0.013--0.022 \ndcg{} for four of five families, while a second, fused model rarely pays.
Candidate lists can flatter an embedder: searching all 8.8M MS MARCO passages (97 queries), Qwen3-Embedding-0.6B at Q5\_K\_M, safe on the lists, loses 0.009 (not equivalent), and only Q6\_K stays equivalent.

Quantizing also changes fewer results than switching models: at its safe level, a model keeps a median 0.93 of its 16-bit top 10 on the BM25 lists, another model of the same \ndcg{} only 0.62.

\section{What repairs it}

\paragraph{The imatrix: free, usually helpful, not always.}
An MS MARCO imatrix adds no bytes (Figure~\ref{fig:fixes}).
At Q3\_K\_M it removes 73--92\% of the loss for three models, 14--66\% for eight, and nothing for EmbeddingGemma, whose final dense layers it never sees, or Qwen3-Reranker-4B (Table~\ref{tab:s_fixes}).
Plain or with it (\textit{+ ims}), nine of sixteen models hold at Q3\_K\_M; with the adapter (\textit{+ cov} and \textit{+ims +cov}) where needed, twelve do (median saving over all models 66\%).

However, it does not help throughout, and makes Qwen3-Reranker-0.6B worse, by 0.0181 [0.0059, 0.0302].
The imatrix does shrink that model's score error (the score change beyond a per-query shift and scale; worth +0.010 on its own), but the plain Q3\_K\_M file's rounding happened to help ranking (+0.034 above the loss of a random error of the same size); the imatrix file removes that \textit{luck}.
On e5-mistral it costs 0.005.
Corrected for the 15 imatrix-versus-plain tests (Holm), neither harm is significant (0.6B reranker: $p_\text{adj} \approx 0.05$).

The domain matters little (target corpora cost $\le$0.006 more than MS MARCO; 16 chunks suffice), the text type more: WikiText costs the 0.6B embedder 0.011, and queries alone recover 13\%, not 47\%.

\paragraph{The adapter: better on half the models, rarely per byte.}
At Q3\_K\_M (r32), the adapter beats the imatrix on seven of the thirteen losing models tested (EmbeddingGemma 65\%, where the imatrix fails) and trails it on six, among them GME, where it is worse than plain.
Rank 8 (+9\,MB) recovers 97\% of KaLM-mini's loss, rank 32 (+40\,MB) 76\% of Qwen3-Embedding-0.6B's, also on TREC-COVID.
Against the free imatrix it rarely pays: it produces the smallest equivalent configuration for only four models: Qwen3-Reranker-0.6B, Qwen3-Reranker-4B (narrowly), jina-nano and RankZephyr-7B.

\paragraph{Why the repairs fall short.}
Both minimize a reconstruction error, while a ranking changes only where close scores swap: passages entering or leaving the top 10 carry about two thirds of the loss (88\% at Q3\_K\_M), and the weight error does not rank recipes (on Qwen3-Embedding-0.6B, IQ4\_XS has the larger error but the smaller loss).
An imatrix weighted by a listwise ranking loss does not beat llama.cpp's either; why rounding can help ranking is open.

\section{Checking a quantization without judgments}

\begin{figure}[t]
\centering
\includegraphics[width=\columnwidth, trim=7 7 7 9, clip]{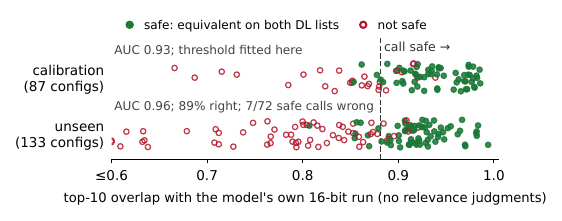}
\caption{The check without judgments: each dot is one configuration, filled if equivalent to 16 bits on both DL lists; the threshold is fitted on the calibration row only.}
\Description{Strip plot of top-10 overlap for 87 calibration and 133 unseen configurations; equivalent ones cluster above 0.88, losing ones below.}
\label{fig:check}
\end{figure}

For each quantized level, we measure the share of its top 10 that is also in the 16-bit top 10 (the top-10 overlap) and predict from it whether the level is \textit{safe}, i.e., equivalent on both DL lists.
Over 87 configurations (plain and imatrix levels of all models but RankZephyr, 60 safe), the overlap separates safe from unsafe with AUC 0.93 [0.87, 0.97; models resampled], against 0.83 for the level order alone (Figure~\ref{fig:check}).
With a threshold fitted on the other models, it is right for 86\% of configurations, against 69\% for calling all safe and 77\% for ``Q4\_K\_M and up'' (McNemar $p$ = 0.039).
Zhou et al.'s score-gap ratio~\cite{zhou2026undetected} reaches AUC 0.85 and 0.88 on unseen configurations, significantly below the overlap's 0.96.

\begin{table}[t]
\caption{The check with DL-fitted thresholds: right calls (wrong of all safe calls) against each set's own verdicts (BEIR: DL's); 50-query: DL verdicts on 50 queries, mean of 200 draws.}
\label{tab:transfer}
\begin{tabular}{@{}lrll@{}}
\toprule
set & configs & top-10 overlap & score error \\
\midrule
DL calibration & 87 & 86\% (7/62) & 83\% (6/57) \\
DL unseen & 133 & 89\% (7/72) & 86\% (3/60) \\
TREC-COVID & 66 & 70\% (20/31) & 88\% (8/19) \\
\quad 50-query & 66 & 91\% (0.3/6) & -- \\
BEIR top-30 & 20 & 80\% (4/11) & 90\% (0/5) \\
NeuCLIR & 23 & 52\% (11/18) & 78\% (4/10) \\
MIRACL-de & 23 & 35\% (15/22) & 83\% (2/7) \\
\bottomrule
\end{tabular}
\end{table}

\paragraph{Transfer.}
Fitted on these configurations, the threshold carries over to 133 unseen configurations on the same lists: vLLM FP8 and 4-bit (GPTQ~\cite{frantar2023gptq}, AWQ~\cite{lin2024awq}) weights, other llama.cpp recipes, six models outside Table~\ref{tab:s_fixes} and the low-rank repairs (AUC 0.96).
It does not carry over unchanged to other collections (Table~\ref{tab:transfer}).
On TREC-COVID, this is mostly test power, as 50 queries rarely certify equivalence: a DL threshold fitted to 50-query verdicts is right for 91\% without TREC-COVID judgments, a refit on 20 judged queries for 92\%.
List depth matters too: cutting the DL BM25 lists to their top 30 nearly doubles the overlap's wrong safe calls, and MIRACL-de's pools of about 10 passages leave a top 10 little to change.
The score error has no such scale and transfers best.

\section{Limitations}

Each verdict rests on one file per level; intervals cover query sampling, not the rounding of another, equally valid file: for Qwen3-Embedding-0.6B at Q4\_K\_M, one of four re-rounded files passes where llama.cpp's fails, and agreement with 16 bits cannot tell which.
Verdicts hold on DL19--23 over MS MARCO passages, which some models were trained on and all calibration data come from; out of domain, TREC-COVID has only 50 queries, BEIR sparse judgments; on NeuCLIR (173 topics, translated news), the rerankers' safe level Q6\_K holds only on the judged pools.
We use one llama.cpp version (b9246, CUDA) and cut passages to 512 tokens (RankZephyr: 300 words).
Whether 0.01 \ndcg{} matters depends on the downstream task: in a RAG test with 5,610 questions, no 4-bit retrieval stack changes answer accuracy by more than 0.006.
\section{Conclusion}

How far an LLM ranker can be quantized differs by model, from Q8\_0 to Q3\_K\_M: below Q8\_0, no level, not even the common Q4\_K\_M, is a safe default, and only deeply judged lists show the full loss.
An MS MARCO imatrix is the first repair to try; a low-rank adapter rarely beats it per byte.
Without judgments, a 16-bit run's top-10 overlap flags unsafe levels on DL-like lists, its score error also on new collections; test the smallest safe level on deeply judged lists from your domain.
Scripts and per-query results: \url{https://github.com/wendli01/p2026-retrieval-quant}.

\begin{acks}
This work was supported by the project FrAInderl, which is co-funded by the European Union.
\end{acks}

\clearpage
\section*{Ethical Considerations}
We use only public models and test collections and no personal data.
The main risk is the one we document: a quantized ranker can lose quality without anyone noticing.
We name the affected models, give a check for them, and recommend testing against a 16-bit rerun on deeply judged lists before deployment.
A few probe queries reveal a hosted ranker's level if it returns scores.
\bibliographystyle{ACM-Reference-Format}
\bibliography{refs}


\begin{thebibliography}{44}


\ifx \showCODEN    \undefined \def \showCODEN     #1{\unskip}     \fi
\ifx \showISBNx    \undefined \def \showISBNx     #1{\unskip}     \fi
\ifx \showISBNxiii \undefined \def \showISBNxiii  #1{\unskip}     \fi
\ifx \showISSN     \undefined \def \showISSN      #1{\unskip}     \fi
\ifx \showLCCN     \undefined \def \showLCCN      #1{\unskip}     \fi
\ifx \shownote     \undefined \def \shownote      #1{#1}          \fi
\ifx \showarticletitle \undefined \def \showarticletitle #1{#1}   \fi
\ifx \showURL      \undefined \def \showURL       {\relax}        \fi
\providecommand\bibfield[2]{#2}
\providecommand\bibinfo[2]{#2}
\providecommand\natexlab[1]{#1}
\providecommand\showeprint[2][]{arXiv:#2}
\makeatletter
\@ifundefined{NAT@parse@date}{}{\let\NAT@parse@date@orig\NAT@parse@date}
\@ifundefined{NAT@parse@date}{}{\def\NAT@parse@date#1#2#3#4#5#6@@{\NAT@parse@date@orig#1#2#3#4#5#6@@\def\NAT@tempyear{0000}\def\NAT@tempexlab{{?}}\ifx\NAT@year\NAT@tempyear\ifx\NAT@exlab\NAT@tempexlab\def\NAT@date{[n.\,d.]}\else\edef\NAT@date{[n.\,d.]\NAT@exlab}\fi\fi}}
\makeatother

\bibitem[Akram et~al\mbox{.}(2026)]%
        {akram2026jinav5}
\bibfield{author}{\bibinfo{person}{Mohammad~Kalim Akram}, \bibinfo{person}{Saba
  Sturua}, \bibinfo{person}{Nastia Havriushenko}, \bibinfo{person}{Quentin
  Herreros}, \bibinfo{person}{Michael G{\"u}nther}, \bibinfo{person}{Maximilian
  Werk}, {and} \bibinfo{person}{Han Xiao}.} \bibinfo{year}{2026}\natexlab{}.
\newblock \bibinfo{title}{jina-embeddings-v5-text: Task-Targeted Embedding
  Distillation}.
\newblock
\showeprint[arxiv]{2602.15547}


\bibitem[Awasthy et~al\mbox{.}(2026)]%
        {awasthy2026granitemlr2}
\bibfield{author}{\bibinfo{person}{Parul Awasthy}, \bibinfo{person}{Aashka
  Trivedi}, \bibinfo{person}{Yushu Yang}, \bibinfo{person}{Ken Barker},
  \bibinfo{person}{Yulong Li}, \bibinfo{person}{Bhavani Iyer},
  \bibinfo{person}{Martin Franz}, \bibinfo{person}{Juergen Bross},
  \bibinfo{person}{Meet Doshi}, \bibinfo{person}{Vignesh P},
  \bibinfo{person}{Vishwajeet Kumar}, \bibinfo{person}{Todd Ward},
  \bibinfo{person}{Abraham Daniels}, \bibinfo{person}{Madison Lee},
  \bibinfo{person}{Luis Lastras}, \bibinfo{person}{Jaydeep Sen}, {and}
  \bibinfo{person}{Radu Florian}.} \bibinfo{year}{2026}\natexlab{}.
\newblock \bibinfo{title}{{Granite} Embedding Multilingual {R2} Models}.
\newblock
\showeprint[arxiv]{2605.13521}


\bibitem[Bajaj et~al\mbox{.}(2016)]%
        {bajaj2016msmarco}
\bibfield{author}{\bibinfo{person}{Payal Bajaj} {et~al\mbox{.}}}
  \bibinfo{year}{2016}\natexlab{}.
\newblock \bibinfo{title}{{MS MARCO}: A Human Generated {MAchine} Reading
  {COmprehension} Dataset}.
\newblock
\showeprint[arxiv]{1611.09268}


\bibitem[Buckley and Voorhees(2004)]%
        {buckley2004incomplete}
\bibfield{author}{\bibinfo{person}{Chris Buckley} {and}
  \bibinfo{person}{Ellen~M. Voorhees}.} \bibinfo{year}{2004}\natexlab{}.
\newblock \showarticletitle{Retrieval Evaluation with Incomplete Information}.
  In \bibinfo{booktitle}{\emph{Proceedings of SIGIR 2004}}.
  \bibinfo{publisher}{ACM}, \bibinfo{address}{New York, NY, USA},
  \bibinfo{pages}{25--32}.
\newblock
\href{https://doi.org/10.1145/1008992.1009000}{doi:\nolinkurl{10.1145/1008992.1009000}}


\bibitem[Craswell et~al\mbox{.}(2021)]%
        {craswell2021dl20}
\bibfield{author}{\bibinfo{person}{Nick Craswell}, \bibinfo{person}{Bhaskar
  Mitra}, \bibinfo{person}{Emine Yilmaz}, {and} \bibinfo{person}{Daniel
  Campos}.} \bibinfo{year}{2021}\natexlab{}.
\newblock \bibinfo{title}{Overview of the {TREC} 2020 Deep Learning Track}.
\newblock
\showeprint[arxiv]{2102.07662}


\bibitem[Craswell et~al\mbox{.}(2025a)]%
        {craswell2025dl21}
\bibfield{author}{\bibinfo{person}{Nick Craswell}, \bibinfo{person}{Bhaskar
  Mitra}, \bibinfo{person}{Emine Yilmaz}, \bibinfo{person}{Daniel Campos},
  {and} \bibinfo{person}{Jimmy Lin}.} \bibinfo{year}{2025}\natexlab{a}.
\newblock \bibinfo{title}{Overview of the {TREC} 2021 Deep Learning Track}.
\newblock
\showeprint[arxiv]{2507.08191}


\bibitem[Craswell et~al\mbox{.}(2025b)]%
        {craswell2025dl22}
\bibfield{author}{\bibinfo{person}{Nick Craswell}, \bibinfo{person}{Bhaskar
  Mitra}, \bibinfo{person}{Emine Yilmaz}, \bibinfo{person}{Daniel Campos},
  \bibinfo{person}{Jimmy Lin}, \bibinfo{person}{Ellen~M. Voorhees}, {and}
  \bibinfo{person}{Ian Soboroff}.} \bibinfo{year}{2025}\natexlab{b}.
\newblock \bibinfo{title}{Overview of the {TREC} 2022 Deep Learning Track}.
\newblock
\showeprint[arxiv]{2507.10865}


\bibitem[Craswell et~al\mbox{.}(2020)]%
        {craswell2020dl19}
\bibfield{author}{\bibinfo{person}{Nick Craswell}, \bibinfo{person}{Bhaskar
  Mitra}, \bibinfo{person}{Emine Yilmaz}, \bibinfo{person}{Daniel Campos},
  {and} \bibinfo{person}{Ellen~M. Voorhees}.} \bibinfo{year}{2020}\natexlab{}.
\newblock \bibinfo{title}{Overview of the {TREC} 2019 Deep Learning Track}.
\newblock
\showeprint[arxiv]{2003.07820}


\bibitem[Craswell et~al\mbox{.}(2025c)]%
        {craswell2025dl23}
\bibfield{author}{\bibinfo{person}{Nick Craswell}, \bibinfo{person}{Bhaskar
  Mitra}, \bibinfo{person}{Emine Yilmaz}, \bibinfo{person}{Hossein~A. Rahmani},
  \bibinfo{person}{Daniel Campos}, \bibinfo{person}{Jimmy Lin},
  \bibinfo{person}{Ellen~M. Voorhees}, {and} \bibinfo{person}{Ian Soboroff}.}
  \bibinfo{year}{2025}\natexlab{c}.
\newblock \bibinfo{title}{Overview of the {TREC} 2023 Deep Learning Track}.
\newblock
\showeprint[arxiv]{2507.08890}


\bibitem[Dutta et~al\mbox{.}(2024)]%
        {dutta2024accuracy}
\bibfield{author}{\bibinfo{person}{Abhinav Dutta}, \bibinfo{person}{Sanjeev
  Krishnan}, \bibinfo{person}{Nipun Kwatra}, {and}
  \bibinfo{person}{Ramachandran Ramjee}.} \bibinfo{year}{2024}\natexlab{}.
\newblock \showarticletitle{Accuracy is Not All You Need}. In
  \bibinfo{booktitle}{\emph{Advances in Neural Information Processing Systems
  (NeurIPS 2024)}}.
\newblock
\showeprint[arxiv]{2407.09141}


\bibitem[Frantar et~al\mbox{.}(2023)]%
        {frantar2023gptq}
\bibfield{author}{\bibinfo{person}{Elias Frantar}, \bibinfo{person}{Saleh
  Ashkboos}, \bibinfo{person}{Torsten Hoefler}, {and} \bibinfo{person}{Dan
  Alistarh}.} \bibinfo{year}{2023}\natexlab{}.
\newblock \showarticletitle{{GPTQ}: Accurate Post-Training Quantization for
  Generative Pre-trained Transformers}. In
  \bibinfo{booktitle}{\emph{Proceedings of ICLR 2023}}.
\newblock
\showeprint[arxiv]{2210.17323}


\bibitem[{ggml-org}(2023)]%
        {ggml2023llamacpp}
\bibfield{author}{\bibinfo{person}{{ggml-org}}.}
  \bibinfo{year}{2023}\natexlab{}.
\newblock \bibinfo{title}{llama.cpp: {LLM} inference in {C/C++}}.
\newblock \bibinfo{howpublished}{GitHub repository}.
\newblock
\urldef\tempurl%
\url{https://github.com/ggml-org/llama.cpp}
\showURL{%
\tempurl}


\bibitem[Han(2026)]%
        {han2026where}
\bibfield{author}{\bibinfo{person}{Hyojung Han}.}
  \bibinfo{year}{2026}\natexlab{}.
\newblock \bibinfo{title}{Where Post-Training Quantization Breaks Text
  Embedders: A Measured Map Across Four Embedder Families}.
\newblock
\showeprint[arxiv]{2609.16391}


\bibitem[Han et~al\mbox{.}(2026)]%
        {han2026drift}
\bibfield{author}{\bibinfo{person}{Hyojung Han}, \bibinfo{person}{Jongmin Kim},
  {and} \bibinfo{person}{Seung-Hun Jeon}.} \bibinfo{year}{2026}\natexlab{}.
\newblock \bibinfo{title}{Quantize by Drift: Label-Free Mixed-Precision
  Post-Training Quantization for Text Embedders}.
\newblock
\showeprint[arxiv]{2610.09227}


\bibitem[Hu et~al\mbox{.}(2025)]%
        {hu2025kalm}
\bibfield{author}{\bibinfo{person}{Xinshuo Hu}, \bibinfo{person}{Zifei Shan},
  \bibinfo{person}{Xinping Zhao}, \bibinfo{person}{Zetian Sun},
  \bibinfo{person}{Zhenyu Liu}, \bibinfo{person}{Dongfang Li},
  \bibinfo{person}{Shaolin Ye}, \bibinfo{person}{Xinyuan Wei},
  \bibinfo{person}{Qian Chen}, \bibinfo{person}{Baotian Hu},
  \bibinfo{person}{Haofen Wang}, \bibinfo{person}{Jun Yu}, {and}
  \bibinfo{person}{Min Zhang}.} \bibinfo{year}{2025}\natexlab{}.
\newblock \bibinfo{title}{{KaLM-Embedding}: Superior Training Data Brings A
  Stronger Embedding Model}.
\newblock
\showeprint[arxiv]{2501.01028}


\bibitem[Jin et~al\mbox{.}(2025)]%
        {jin2025longrag}
\bibfield{author}{\bibinfo{person}{Bowen Jin}, \bibinfo{person}{Jinsung Yoon},
  \bibinfo{person}{Jiawei Han}, {and} \bibinfo{person}{Sercan~O. Arik}.}
  \bibinfo{year}{2025}\natexlab{}.
\newblock \showarticletitle{Long-Context {LLMs} Meet {RAG}: Overcoming
  Challenges for Long Inputs in {RAG}}. In
  \bibinfo{booktitle}{\emph{Proceedings of ICLR 2025}}.
\newblock
\showeprint[arxiv]{2410.05983}


\bibitem[Kawrakow(2024)]%
        {llamacpp4861}
\bibfield{author}{\bibinfo{person}{Iwan Kawrakow}.}
  \bibinfo{year}{2024}\natexlab{}.
\newblock \bibinfo{title}{Importance Matrix calculation}.
\newblock \bibinfo{howpublished}{llama.cpp pull request \#4861}.
\newblock
\urldef\tempurl%
\url{https://github.com/ggml-org/llama.cpp/pull/4861}
\showURL{%
\tempurl}


\bibitem[Kurt(2026)]%
        {kurt2026whichquant}
\bibfield{author}{\bibinfo{person}{Uygar Kurt}.}
  \bibinfo{year}{2026}\natexlab{}.
\newblock \bibinfo{title}{Which Quantization Should {I} Use? {A} Unified
  Evaluation of llama.cpp Quantization on {Llama-3.1-8B-Instruct}}.
\newblock
\showeprint[arxiv]{2601.14277}


\bibitem[Kurtic et~al\mbox{.}(2025)]%
        {kurtic2025bf16}
\bibfield{author}{\bibinfo{person}{Eldar Kurtic},
  \bibinfo{person}{Alexandre~Noll Marques}, \bibinfo{person}{Shubhra Pandit},
  \bibinfo{person}{Mark Kurtz}, {and} \bibinfo{person}{Dan Alistarh}.}
  \bibinfo{year}{2025}\natexlab{}.
\newblock \showarticletitle{``Give Me {BF16} or Give Me Death''?
  Accuracy-Performance Trade-Offs in {LLM} Quantization}. In
  \bibinfo{booktitle}{\emph{Proceedings of ACL 2025 (Volume 1: Long Papers)}}.
  \bibinfo{pages}{26872--26886}.
\newblock
\href{https://doi.org/10.18653/v1/2025.acl-long.1304}{doi:\nolinkurl{10.18653/v1/2025.acl-long.1304}}


\bibitem[Kwon et~al\mbox{.}(2023)]%
        {kwon2023vllm}
\bibfield{author}{\bibinfo{person}{Woosuk Kwon}, \bibinfo{person}{Zhuohan Li},
  \bibinfo{person}{Siyuan Zhuang}, \bibinfo{person}{Ying Sheng},
  \bibinfo{person}{Lianmin Zheng}, \bibinfo{person}{Cody~Hao Yu},
  \bibinfo{person}{Joseph~E. Gonzalez}, \bibinfo{person}{Hao Zhang}, {and}
  \bibinfo{person}{Ion Stoica}.} \bibinfo{year}{2023}\natexlab{}.
\newblock \showarticletitle{Efficient Memory Management for Large Language
  Model Serving with {PagedAttention}}. In
  \bibinfo{booktitle}{\emph{Proceedings of SOSP 2023}}.
  \bibinfo{pages}{611--626}.
\newblock
\href{https://doi.org/10.1145/3600006.3613165}{doi:\nolinkurl{10.1145/3600006.3613165}}


\bibitem[Lawrie et~al\mbox{.}(2023)]%
        {lawrie2023neuclir22}
\bibfield{author}{\bibinfo{person}{Dawn Lawrie}, \bibinfo{person}{Sean
  MacAvaney}, \bibinfo{person}{James Mayfield}, \bibinfo{person}{Paul McNamee},
  \bibinfo{person}{Douglas~W. Oard}, \bibinfo{person}{Luca Soldaini}, {and}
  \bibinfo{person}{Eugene Yang}.} \bibinfo{year}{2023}\natexlab{}.
\newblock \bibinfo{title}{Overview of the {TREC} 2022 {NeuCLIR} Track}.
\newblock
\showeprint[arxiv]{2304.12367}


\bibitem[Lawrie et~al\mbox{.}(2024)]%
        {lawrie2024neuclir23}
\bibfield{author}{\bibinfo{person}{Dawn Lawrie}, \bibinfo{person}{Sean
  MacAvaney}, \bibinfo{person}{James Mayfield}, \bibinfo{person}{Paul McNamee},
  \bibinfo{person}{Douglas~W. Oard}, \bibinfo{person}{Luca Soldaini}, {and}
  \bibinfo{person}{Eugene Yang}.} \bibinfo{year}{2024}\natexlab{}.
\newblock \bibinfo{title}{Overview of the {TREC} 2023 {NeuCLIR} Track}.
\newblock
\showeprint[arxiv]{2404.08071}


\bibitem[Lawrie et~al\mbox{.}(2025)]%
        {lawrie2025neuclir24}
\bibfield{author}{\bibinfo{person}{Dawn Lawrie}, \bibinfo{person}{Sean
  MacAvaney}, \bibinfo{person}{James Mayfield}, \bibinfo{person}{Paul McNamee},
  \bibinfo{person}{Douglas~W. Oard}, \bibinfo{person}{Luca Soldaini}, {and}
  \bibinfo{person}{Eugene Yang}.} \bibinfo{year}{2025}\natexlab{}.
\newblock \bibinfo{title}{Overview of the {TREC} 2024 {NeuCLIR} Track}.
\newblock
\showeprint[arxiv]{2509.14355}


\bibitem[Lee et~al\mbox{.}(2025)]%
        {lee2025mxbaiv2}
\bibfield{author}{\bibinfo{person}{Sean Lee}, \bibinfo{person}{Rui Huang},
  \bibinfo{person}{Aamir Shakir}, {and} \bibinfo{person}{Julius Lipp}.}
  \bibinfo{year}{2025}\natexlab{}.
\newblock \bibinfo{title}{Baked-in Brilliance: Reranking Meets {RL} with
  mxbai-rerank-v2}.
\newblock \bibinfo{howpublished}{Mixedbread blog, 2025-03-13}.
\newblock
\urldef\tempurl%
\url{https://www.mixedbread.com/blog/mxbai-rerank-v2}
\showURL{%
\tempurl}


\bibitem[{Lightblue}(2025)]%
        {lightblue2025lbreranker}
\bibfield{author}{\bibinfo{person}{{Lightblue}}.}
  \bibinfo{year}{2025}\natexlab{}.
\newblock \bibinfo{title}{lb-reranker-0.5B-v1.0}.
\newblock \bibinfo{howpublished}{Hugging Face model card}.
\newblock
\urldef\tempurl%
\url{https://huggingface.co/lightblue/lb-reranker-0.5B-v1.0}
\showURL{%
\tempurl}


\bibitem[Lin et~al\mbox{.}(2024)]%
        {lin2024awq}
\bibfield{author}{\bibinfo{person}{Ji Lin}, \bibinfo{person}{Jiaming Tang},
  \bibinfo{person}{Haotian Tang}, \bibinfo{person}{Shang Yang},
  \bibinfo{person}{Wei-Ming Chen}, \bibinfo{person}{Wei-Chen Wang},
  \bibinfo{person}{Guangxuan Xiao}, \bibinfo{person}{Xingyu Dang},
  \bibinfo{person}{Chuang Gan}, {and} \bibinfo{person}{Song Han}.}
  \bibinfo{year}{2024}\natexlab{}.
\newblock \showarticletitle{{AWQ}: Activation-aware Weight Quantization for
  {LLM} Compression and Acceleration}. In \bibinfo{booktitle}{\emph{Proceedings
  of MLSys 2024}}.
\newblock
\showeprint[arxiv]{2306.00978}


\bibitem[Liu et~al\mbox{.}(2024)]%
        {liu2024eora}
\bibfield{author}{\bibinfo{person}{Shih-Yang Liu}, \bibinfo{person}{Maksim
  Khadkevich}, \bibinfo{person}{Nai~Chit Fung}, \bibinfo{person}{Charbel Sakr},
  \bibinfo{person}{Chao-Han~Huck Yang}, \bibinfo{person}{Chien-Yi Wang},
  \bibinfo{person}{Saurav Muralidharan}, \bibinfo{person}{Hongxu Yin},
  \bibinfo{person}{Kwang-Ting Cheng}, \bibinfo{person}{Jan Kautz},
  \bibinfo{person}{Yu-Chiang~Frank Wang}, \bibinfo{person}{Pavlo Molchanov},
  {and} \bibinfo{person}{Min-Hung Chen}.} \bibinfo{year}{2024}\natexlab{}.
\newblock \bibinfo{title}{{EoRA}: Fine-tuning-free Compensation for Compressed
  {LLM} with Eigenspace Low-Rank Approximation}.
\newblock
\showeprint[arxiv]{2410.21271}


\bibitem[Mekala et~al\mbox{.}(2025)]%
        {mekala2025quantlong}
\bibfield{author}{\bibinfo{person}{Anmol Mekala}, \bibinfo{person}{Anirudh
  Atmakuru}, \bibinfo{person}{Yixiao Song}, \bibinfo{person}{Marzena
  Karpinska}, {and} \bibinfo{person}{Mohit Iyyer}.}
  \bibinfo{year}{2025}\natexlab{}.
\newblock \showarticletitle{Does Quantization Affect Models' Performance on
  Long-Context Tasks?}. In \bibinfo{booktitle}{\emph{Proceedings of EMNLP
  2025}}. \bibinfo{pages}{9422--9470}.
\newblock
\href{https://doi.org/10.18653/v1/2025.emnlp-main.479}{doi:\nolinkurl{10.18653/v1/2025.emnlp-main.479}}


\bibitem[{Microsoft}(2026)]%
        {microsoft2026harrier}
\bibfield{author}{\bibinfo{person}{{Microsoft}}.}
  \bibinfo{year}{2026}\natexlab{}.
\newblock \bibinfo{title}{harrier-oss-v1-270m}.
\newblock \bibinfo{howpublished}{Hugging Face model card, released 2026-03-30}.
\newblock
\urldef\tempurl%
\url{https://huggingface.co/microsoft/harrier-oss-v1-270m}
\showURL{%
\tempurl}


\bibitem[Nikoli{\'c} et~al\mbox{.}(2026)]%
        {nikolic2026displacement}
\bibfield{author}{\bibinfo{person}{Milo{\v{s}} Nikoli{\'c}},
  \bibinfo{person}{Ali~Hadi Zadeh}, \bibinfo{person}{Enrique~Torres Sanchez},
  {and} \bibinfo{person}{Andreas Moshovos}.} \bibinfo{year}{2026}\natexlab{}.
\newblock \showarticletitle{Displacement Is Not Direction: Evaluating Fidelity
  Metrics for Quantized {LLM} Deployment}. In
  \bibinfo{booktitle}{\emph{Proceedings of EMNLP 2026: Industry Track}}.
  \bibinfo{pages}{3025--3039}.
\newblock
\href{https://doi.org/10.18653/2026.emnlp-industry.178}{doi:\nolinkurl{10.18653/2026.emnlp-industry.178}}


\bibitem[Pradeep et~al\mbox{.}(2023)]%
        {pradeep2023rankzephyr}
\bibfield{author}{\bibinfo{person}{Ronak Pradeep}, \bibinfo{person}{Sahel
  Sharifymoghaddam}, {and} \bibinfo{person}{Jimmy Lin}.}
  \bibinfo{year}{2023}\natexlab{}.
\newblock \bibinfo{title}{{RankZephyr}: Effective and Robust Zero-Shot Listwise
  Reranking is a Breeze!}
\newblock
\showeprint[arxiv]{2312.02724}


\bibitem[Schuirmann(1987)]%
        {schuirmann1987comparison}
\bibfield{author}{\bibinfo{person}{Donald~J. Schuirmann}.}
  \bibinfo{year}{1987}\natexlab{}.
\newblock \showarticletitle{A Comparison of the Two One-Sided Tests Procedure
  and the Power Approach for Assessing the Equivalence of Average
  Bioavailability}.
\newblock \bibinfo{journal}{\emph{Journal of Pharmacokinetics and
  Biopharmaceutics}} \bibinfo{volume}{15}, \bibinfo{number}{6}
  (\bibinfo{year}{1987}), \bibinfo{pages}{657--680}.
\newblock
\href{https://doi.org/10.1007/BF01068419}{doi:\nolinkurl{10.1007/BF01068419}}


\bibitem[Thakur et~al\mbox{.}(2021)]%
        {thakur2021beir}
\bibfield{author}{\bibinfo{person}{Nandan Thakur}, \bibinfo{person}{Nils
  Reimers}, \bibinfo{person}{Andreas Rücklé}, \bibinfo{person}{Abhishek
  Srivastava}, {and} \bibinfo{person}{Iryna Gurevych}.}
  \bibinfo{year}{2021}\natexlab{}.
\newblock \showarticletitle{{BEIR}: A Heterogenous Benchmark for Zero-shot
  Evaluation of Information Retrieval Models}. In
  \bibinfo{booktitle}{\emph{NeurIPS 2021 Datasets and Benchmarks Track}}.
\newblock
\showeprint[arxiv]{2104.08663}


\bibitem[Vera et~al\mbox{.}(2025)]%
        {vera2025embeddinggemma}
\bibfield{author}{\bibinfo{person}{Henrique~Schechter Vera} {et~al\mbox{.}}}
  \bibinfo{year}{2025}\natexlab{}.
\newblock \bibinfo{title}{{EmbeddingGemma}: Powerful and Lightweight Text
  Representations}.
\newblock
\showeprint[arxiv]{2509.20354}


\bibitem[Voorhees et~al\mbox{.}(2020)]%
        {voorhees2020treccovid}
\bibfield{author}{\bibinfo{person}{Ellen Voorhees}, \bibinfo{person}{Tasmeer
  Alam}, \bibinfo{person}{Steven Bedrick}, \bibinfo{person}{Dina
  Demner-Fushman}, \bibinfo{person}{William~R. Hersh}, \bibinfo{person}{Kyle
  Lo}, \bibinfo{person}{Kirk Roberts}, \bibinfo{person}{Ian Soboroff}, {and}
  \bibinfo{person}{Lucy~Lu Wang}.} \bibinfo{year}{2020}\natexlab{}.
\newblock \showarticletitle{{TREC-COVID}: Constructing a Pandemic Information
  Retrieval Test Collection}.
\newblock \bibinfo{journal}{\emph{ACM SIGIR Forum}} \bibinfo{volume}{54},
  \bibinfo{number}{1} (\bibinfo{year}{2020}), \bibinfo{pages}{1--12}.
\newblock
\href{https://doi.org/10.1145/3451964.3451965}{doi:\nolinkurl{10.1145/3451964.3451965}}


\bibitem[Wang et~al\mbox{.}(2024)]%
        {wang2024e5mistral}
\bibfield{author}{\bibinfo{person}{Liang Wang}, \bibinfo{person}{Nan Yang},
  \bibinfo{person}{Xiaolong Huang}, \bibinfo{person}{Linjun Yang},
  \bibinfo{person}{Rangan Majumder}, {and} \bibinfo{person}{Furu Wei}.}
  \bibinfo{year}{2024}\natexlab{}.
\newblock \showarticletitle{Improving Text Embeddings with Large Language
  Models}. In \bibinfo{booktitle}{\emph{Proceedings of ACL 2024 (Volume 1: Long
  Papers)}}. \bibinfo{pages}{11897--11916}.
\newblock
\href{https://doi.org/10.18653/v1/2024.acl-long.642}{doi:\nolinkurl{10.18653/v1/2024.acl-long.642}}


\bibitem[Weller et~al\mbox{.}(2025)]%
        {weller2025rank1}
\bibfield{author}{\bibinfo{person}{Orion Weller}, \bibinfo{person}{Kathryn
  Ricci}, \bibinfo{person}{Eugene Yang}, \bibinfo{person}{Andrew Yates},
  \bibinfo{person}{Dawn Lawrie}, {and} \bibinfo{person}{Benjamin~Van Durme}.}
  \bibinfo{year}{2025}\natexlab{}.
\newblock \showarticletitle{{Rank1}: Test-Time Compute for Reranking in
  Information Retrieval}. In \bibinfo{booktitle}{\emph{Conference on Language
  Modeling (COLM 2025)}}.
\newblock
\showeprint[arxiv]{2502.18418}


\bibitem[Yang et~al\mbox{.}(2026)]%
        {yang2026lowprecision}
\bibfield{author}{\bibinfo{person}{Kisu Yang}, \bibinfo{person}{Yoonna Jang},
  \bibinfo{person}{Hwanseok Jang}, \bibinfo{person}{Kenneth Choi},
  \bibinfo{person}{Isabelle Augenstein}, {and} \bibinfo{person}{Heuiseok Lim}.}
  \bibinfo{year}{2026}\natexlab{}.
\newblock \showarticletitle{Reliable Evaluation Protocol for Low-Precision
  Retrieval}. In \bibinfo{booktitle}{\emph{Proceedings of ACL 2026 (Volume 2:
  Short Papers)}}. \bibinfo{pages}{396--409}.
\newblock
\href{https://doi.org/10.18653/v1/2026.acl-short.33}{doi:\nolinkurl{10.18653/v1/2026.acl-short.33}}


\bibitem[Yue et~al\mbox{.}(2025)]%
        {yue2025inference}
\bibfield{author}{\bibinfo{person}{Zhenrui Yue}, \bibinfo{person}{Honglei
  Zhuang}, \bibinfo{person}{Aijun Bai}, \bibinfo{person}{Kai Hui},
  \bibinfo{person}{Rolf Jagerman}, \bibinfo{person}{Hansi Zeng},
  \bibinfo{person}{Zhen Qin}, \bibinfo{person}{Dong Wang},
  \bibinfo{person}{Xuanhui Wang}, {and} \bibinfo{person}{Michael Bendersky}.}
  \bibinfo{year}{2025}\natexlab{}.
\newblock \showarticletitle{Inference Scaling for Long-Context Retrieval
  Augmented Generation}. In \bibinfo{booktitle}{\emph{Proceedings of ICLR
  2025}}.
\newblock
\showeprint[arxiv]{2410.04343}


\bibitem[Zhang et~al\mbox{.}(2024)]%
        {zhang2024lqer}
\bibfield{author}{\bibinfo{person}{Cheng Zhang}, \bibinfo{person}{Jianyi
  Cheng}, \bibinfo{person}{George~A. Constantinides}, {and}
  \bibinfo{person}{Yiren Zhao}.} \bibinfo{year}{2024}\natexlab{}.
\newblock \showarticletitle{{LQER}: Low-Rank Quantization Error Reconstruction
  for {LLMs}}. In \bibinfo{booktitle}{\emph{Proceedings of ICML 2024}}.
  \bibinfo{pages}{58763--58779}.
\newblock
\showeprint[arxiv]{2402.02446}


\bibitem[Zhang et~al\mbox{.}(2023)]%
        {zhang2023miracl}
\bibfield{author}{\bibinfo{person}{Xinyu Zhang}, \bibinfo{person}{Nandan
  Thakur}, \bibinfo{person}{Odunayo Ogundepo}, \bibinfo{person}{Ehsan
  Kamalloo}, \bibinfo{person}{David Alfonso-Hermelo},
  \bibinfo{person}{Xiaoguang Li}, \bibinfo{person}{Qun Liu},
  \bibinfo{person}{Mehdi Rezagholizadeh}, {and} \bibinfo{person}{Jimmy Lin}.}
  \bibinfo{year}{2023}\natexlab{}.
\newblock \showarticletitle{{MIRACL}: A Multilingual Retrieval Dataset Covering
  18 Diverse Languages}.
\newblock \bibinfo{journal}{\emph{Transactions of the Association for
  Computational Linguistics}}  \bibinfo{volume}{11} (\bibinfo{year}{2023}),
  \bibinfo{pages}{1114--1131}.
\newblock
\href{https://doi.org/10.1162/tacl_a_00595}{doi:\nolinkurl{10.1162/tacl_a_00595}}


\bibitem[Zhang et~al\mbox{.}(2025b)]%
        {zhang2025gme}
\bibfield{author}{\bibinfo{person}{Xin Zhang}, \bibinfo{person}{Yanzhao Zhang},
  \bibinfo{person}{Wen Xie}, \bibinfo{person}{Mingxin Li},
  \bibinfo{person}{Ziqi Dai}, \bibinfo{person}{Dingkun Long},
  \bibinfo{person}{Pengjun Xie}, \bibinfo{person}{Meishan Zhang},
  \bibinfo{person}{Wenjie Li}, {and} \bibinfo{person}{Min Zhang}.}
  \bibinfo{year}{2025}\natexlab{b}.
\newblock \showarticletitle{Bridging Modalities: Improving Universal Multimodal
  Retrieval by Multimodal Large Language Models}. In
  \bibinfo{booktitle}{\emph{Proceedings of CVPR 2025}}.
  \bibinfo{pages}{9274--9285}.
\newblock
\showeprint[arxiv]{2412.16855}


\bibitem[Zhang et~al\mbox{.}(2025a)]%
        {zhang2025qwen3emb}
\bibfield{author}{\bibinfo{person}{Yanzhao Zhang}, \bibinfo{person}{Mingxin
  Li}, \bibinfo{person}{Dingkun Long}, \bibinfo{person}{Xin Zhang},
  \bibinfo{person}{Huan Lin}, \bibinfo{person}{Baosong Yang},
  \bibinfo{person}{Pengjun Xie}, \bibinfo{person}{An Yang},
  \bibinfo{person}{Dayiheng Liu}, \bibinfo{person}{Junyang Lin},
  \bibinfo{person}{Fei Huang}, {and} \bibinfo{person}{Jingren Zhou}.}
  \bibinfo{year}{2025}\natexlab{a}.
\newblock \bibinfo{title}{{Qwen3} Embedding: Advancing Text Embedding and
  Reranking Through Foundation Models}.
\newblock
\showeprint[arxiv]{2506.05176}


\bibitem[Zhou et~al\mbox{.}(2026)]%
        {zhou2026undetected}
\bibfield{author}{\bibinfo{person}{Luca Zhou}, \bibinfo{person}{Alessandro
  Zirilli}, \bibinfo{person}{Daniele Solombrino}, \bibinfo{person}{Roberto
  Dessì}, {and} \bibinfo{person}{Emanuele Rodolà}.}
  \bibinfo{year}{2026}\natexlab{}.
\newblock \bibinfo{title}{The Undetected Damage of Quantization on Retrieval
  and How to Fix It}.
\newblock
\showeprint[arxiv]{2609.24322}


\end{thebibliography}

\end{document}